\documentclass[11pt,letterpaper]{article}
\usepackage[margin=1.02in]{geometry}
\usepackage{amsmath,amssymb,amsthm,booktabs}
\usepackage{tikz}
\definecolor{ink}{RGB}{16,77,89}
\usepackage[colorlinks=true,allcolors=ink]{hyperref}
\hypersetup{pdftitle={Duality can increase the complexity of perfect secret
sharing},pdfauthor={Sarvesh Kapre}}
\newcommand{\lead}[1]{\par\medskip\noindent\textbf{#1}\enspace}
\newcommand{\startpage}{\clearpage}

\newtheorem{theorem}{Theorem}
\newtheorem{lemma}[theorem]{Lemma}
\newcommand{\G}{\Gamma}
\newcommand{\dual}{\Gamma^{\perp}}

\newcommand{\bits}{\log_2}
\newcommand{\code}[1]{\texttt{\small #1}}
\begin{document}
\begin{center}
{\Large\bfseries Duality can increase the complexity\\[3pt] of perfect secret sharing\par}
\medskip
{\large\href{https://orcid.org/0009-0002-9326-9895}{Sarvesh Kapre}}\par
\smallskip
{\small Independent researcher \quad$\cdot$\quad December 25, 2026}
\end{center}

\begin{abstract}
A coalition can recover a secret under the dual access rule exactly when
its complement cannot recover it under the original rule. Does this
exchange preserve the cost of perfect secret sharing? We disprove
Csirmaz's first conjecture by exhibiting a connected access structure on
175 participants for which the infimum of the largest share entropy
divided by the secret entropy is one, while the dual infimum is at
least \(1926/1925\). The construction gives every element of a matroid a
share and authorizes the spanning sets. We show that every finite
loopless almost-entropic matroid of positive rank admits such a scheme
with cost arbitrarily close to one. We use Tverberg's theorem to partition a fixed set of share
tuples into secret classes with identical unauthorized marginals.
Privacy holds exactly at each finite stage. For the dual, a stability estimate forces every low-cost scheme
to approximate the same rank table, where a five-variable information
inequality gives the gap.
\end{abstract}

\section{Introduction}
Suppose any two of four participants can open a safe. Under the dual
rule, a group can open it exactly when the people outside the group
cannot. Three people are now needed. Yet the cost stays the same.
In either case, one field element per person suffices to share a secret
of one field element. In Shamir's construction \cite{shamir}, choose a
polynomial uniformly with the secret as its
constant term and degree at most one or two, respectively.
Give out its values at four distinct nonzero field points. Enough
values determine the polynomial by interpolation. With one fewer
value, every choice of the constant term gives exactly one polynomial.

Is the cost always the same? For linear schemes, duality preserves the
optimum \cite[Claim~14]{csirmaz}. For unrestricted perfect schemes,
we show that even the infima can differ. The distinction between an
infimum and a minimum matters. Our less expensive schemes approach
unit cost. Whether a single scheme attains it is a separate question.

\lead{Why approximation is hard to use.}
Revealing the first bit of a uniform \(m\)-bit secret leaks only a
fraction \(1/m\) of its entropy. The observer nevertheless knows that
bit with certainty. Adding information to a share cannot undo this
disclosure. How can an approximate entropy calculation produce
\emph{exact} privacy?

We begin with a table of possible shares, one row per possible deal. We keep rows
that every authorized coalition can tell apart. Then we divide the
rows into classes and choose probabilities within each class so that
every unauthorized coalition sees the same distribution in every
class. The class label becomes the secret. Figure~\ref{fig:square}
shows this step for just four rows.

\lead{Why the dual costs more.}
A participant who turns a losing coalition into a winning one
must supply a whole secret's worth of information. If every share
is barely larger than the secret, that leaves very little freedom.
We use these pivotal coalitions to bound the joint entropy of
\emph{every} group. Grouping the shares into five blocks then lets us apply an
entropy inequality. It forces at least one share to exceed the secret
entropy by a fixed fraction.

\startpage
\subsection{What changes when all 175 elements receive shares?}
Mart\'i-Farr\'e and Padr\'o \cite{mp} studied optimal rates for dual access
structures. Csirmaz \cite[Conjecture~1]{csirmaz} asked whether their
infimal information ratios agree. Kaced \cite{kaced} had shown that
duality can take a limit of scaled entropy tables outside this class.
Using this obstruction, Csirmaz \cite[Theorem~21]{csirmaz} obtained a
separation for almost-ideal access structures. He used one element of a
175-element matroid for the secret and the remaining 174 for shares.
Beimel, Farr\`as and Moya \cite[Theorem~1.10]{bfm} separated optimal
ratios for statistical sharing. Results on high slices \cite{high}
address specific constructions and black-box dualization.

We use all 175 elements for shares. A coalition qualifies if it contains
a basis. A basis has rank one unit larger than the largest unauthorized
rank. That difference gives enough rows to encode a secret while
matching the distributions of all unauthorized views. Conversely, the
failure of a particular dual entropy table would say little if a cheaper
scheme could use another table. Lemma~\ref{lem:stability} shows why
every such scheme would face the same obstruction.

\lead{Subsequent work.}
The first version of this construction appeared on December 5
\cite{first}. Peng \cite[Theorems~1.1 and~6.1]{peng} subsequently
proved an approximation theorem for all finite access structures and
gave a nine-participant separation with dual cost at least \(336/335\).
Lasri \cite[Theorem~1.1]{lasri} then obtained polynomially growing gaps
with the smaller infimum still equal to one. Here we give a direct
geometric proof for spanning sets and a quantitative bound on the
original 175 elements. The proof of Theorem~\ref{thm:main} uses neither later result.

\section{Preliminaries and main result}
\subsection{Access structures and cost}
Let \(P\) be a finite participant set. An access structure \(\G\) is an increasing family
of subsets of \(P\), with \(\varnothing\notin\G\) and \(P\in\G\). We call members of
\(\G\) qualified or authorized. Its dual is
\[
  \dual=\{A\subseteq P:P\setminus A\notin\G\}.
\]
A perfect scheme has a discrete secret \(S\) with \(0<H(S)<\infty\) and shares \(X_i\) of
finite entropy. Write \(X_A=(X_i)_{i\in A}\). The reconstruction and privacy requirements
are respectively
\[
 H(S\mid X_A)=0\quad(A\in\G),\qquad
 H(S\mid X_U)=H(S)\quad(U\notin\G).
\]
The complexity in Csirmaz's conjecture is
\[
 \sigma(\G)=\inf_{\text{perfect schemes for }\G}\ 
                  \max_{i\in P}\frac{H(X_i)}{H(S)}.
\]
\noindent A participant is \emph{important} if adding it to some unqualified coalition
makes the coalition qualified. An access structure is \emph{connected} if every
participant is important.

All logarithms are to base two. For a pivotal pair \(U,U\cup\{i\}\),
privacy and reconstruction give
\(H(S)=I(S;X_i\mid X_U)\le H(X_i)\).
Thus a connected structure costs at least one. Cost one is an infimum.
Attainment would require a single scheme realizing it.

\startpage
\subsection{Rank, entropy and approximation}
A polymatroid rank on a finite set is a nondecreasing function \(r\)
with \(r(\varnothing)=0\) and
\(r(A)+r(B)\ge r(A\cup B)+r(A\cap B)\).
In particular, the gain \(r(i\mid A)=r(A\cup\{i\})-r(A)\) decreases
weakly as the conditioning set grows. Joint entropies form a
polymatroid. A matroid rank is integer-valued with all singleton
ranks at most one. It is loopless when each singleton has rank one.
Write \(R=r(P)\). A set spans if its rank is \(R\), and a basis
is a minimal spanning set. A subset \(I\) with \(r(I)=|I|\)
is independent and extends to a basis. A basis of a subset \(A\)
is a maximal independent subset of \(A\) and has size \(r(A)\).

We call a rank almost entropic if it can be approximated arbitrarily
closely on all sets at once by positive scalar multiples of entropy
profiles. Matching ranks approximately gives control of cardinalities
on an exponential scale. We will use that control to obtain both
entropy identities above as equalities, before passing to any limit.

\begin{theorem}\label{thm:main}
There is a connected access structure \(\G\) on 175 participants with connected dual for which
\[
               \sigma(\G)=1,\qquad \sigma(\dual)\ge 1+\frac1{1925}.
\]
Finite perfect schemes approach the primal infimum. The dual bound holds for discrete
shares of finite entropy.
\end{theorem}

\section{The 175-participant access structure}
We can test a coalition by counting its members in five blocks.
Each union of blocks has a capacity. Each member outside the union
can add at most one unit. Take the smallest of these upper bounds.
Let \(K=\{a,b,c,d,e\}\) and let \(p\) be the tightened column of Csirmaz's Table~2
\cite{csirmaz}. Concatenation denotes a set of labels. The following table gives all 32
entries.
\begin{center}
\begin{tabular}{@{}lr@{\hspace{3.0em}}lr@{}}
\toprule
\(J\) & \(p(J)\) & \(J\) & \(p(J)\)\\
\midrule
\(\varnothing\) & 0 & \(de\) & 72\\
\(a\) & 37 & \(abc\) & 89\\
\(b,c\) & 31 & \(abd,abe,acd,ace\) & 77\\
\(d,e\) & 38 & \(ade,bde,cde\) & 81\\
\(ab,ac\) & 65 & \(bcd,bce\) & 73\\
\(ad,ae\) & 63 & all four-element sets & 89\\
\(bc\) & 57 & \(abcde\) & 89\\
\(bd,be,cd,ce\) & 56 & &\\
\bottomrule
\end{tabular}
\end{center}
Partition \(P\) into labeled blocks \(G_i\) of sizes \(p(\{i\})\). Thus
\(|P|=37+31+31+38+38=175\). Write \(G_J=\bigcup_{i\in J}G_i\). Define
\begin{equation}\label{eq:rank}
  r(A)=\min_{J\subseteq K}\bigl(p(J)+|A\setminus G_J|\bigr),
  \qquad \G=\{A\subseteq P:r(A)=89\}.
\end{equation}
For example, \(G_{abd}\) has 106 participants but rank only 77.
Adding eleven participants can raise its rank to at most 88. In
contrast, the 99 participants in \(G_{abc}\) already qualify.

\startpage
\subsection{Why the test is a matroid rank}
The integer polymatroid \(p\) is almost entropic by Csirmaz's
Claim~22 and Table~2 \cite{csirmaz}. Split each element into unit
pieces by Lemma~10 and Theorem~12 of that paper. This produces a
loopless almost-entropic matroid. To see the formula, consider splitting
an element of weight \(v+w\). If we select only the piece of weight
\(v\), the new rank is the smaller of the old rank with that element
and the old rank without it plus \(v\). Repeating this choice over
the five blocks gives precisely the minimum in \eqref{eq:rank}.

In particular, \(r(G_J)=p(J)\). Indeed, for every \(L\subseteq K\),
\[
  p(J)\le p(J\cup L)\le p(L)+\sum_{i\in J\setminus L}p(\{i\})
                    =p(L)+|G_J\setminus G_L|,
\]
and \(L=J\) gives equality in the minimum. Thus \(r(P)=89\).
Each participant \(i\) lies in some basis \(B\) and is pivotal for
\(B\setminus\{i\}\). In the dual, \(P\setminus B\) fails and adding
\(i\) makes it qualify. This proves connectivity on both sides.

\section{Perfect schemes from almost-entropic ranks}\label{sec:perfect}
\subsection{Privacy as a common point}
Suppose Alice and Bob must cooperate to read one bit. Consider the
four possible rows \(00,01,10,11\). Read each row as a point in the square below. A
mixture of rows gives a point whose coordinates are the
probabilities that Alice and Bob, respectively, see a one.
\begin{figure}[!ht]
\centering
\begin{tikzpicture}[x=1cm,y=1cm]
\draw[black!35] (0,0) rectangle (2.35,2.35);
\draw[ink,line width=1.45pt] (0,0)--(2.35,2.35);
\draw[black,line width=1.1pt,dashed] (0,2.35)--(2.35,0);
\fill[ink] (0,0) circle(2.9pt) (2.35,2.35) circle(2.9pt);
\draw[fill=white,line width=1pt] (-.08,2.27) rectangle (.08,2.43)
(2.27,-.08) rectangle (2.43,.08);
\node[left] at (-.09,0) {\(00\)};
\node[left] at (-.09,2.35) {\(01\)};
\node[right] at (2.45,0) {\(10\)};
\node[right] at (2.45,2.35) {\(11\)};
\draw[fill=white,line width=1pt] (1.175,1.175) circle (3pt);
\draw[thin] (1.29,1.175)--(3.6,1.175);
\node[right] at (3.6,1.175) {\(\left(\tfrac12,\tfrac12\right)\) \quad same two marginals};
\draw[ink,line width=1.45pt] (3.65,2.1)--(4.35,2.1);
\node[right] at (4.45,2.1) {\textbf{Secret 0}\quad \(00\) or \(11\), equally likely};
\draw[black,line width=1.1pt,dashed] (3.65,.25)--(4.35,.25);
\node[right] at (4.45,.25) {\textbf{Secret 1}\quad \(01\) or \(10\), equally likely};
\end{tikzpicture}
\caption{Each diagonal gives a different way to sample the same
marginals. Either person sees a fair bit. Together they can tell
whether the two bits agree, and hence which diagonal was used.}
\label{fig:square}
\end{figure}
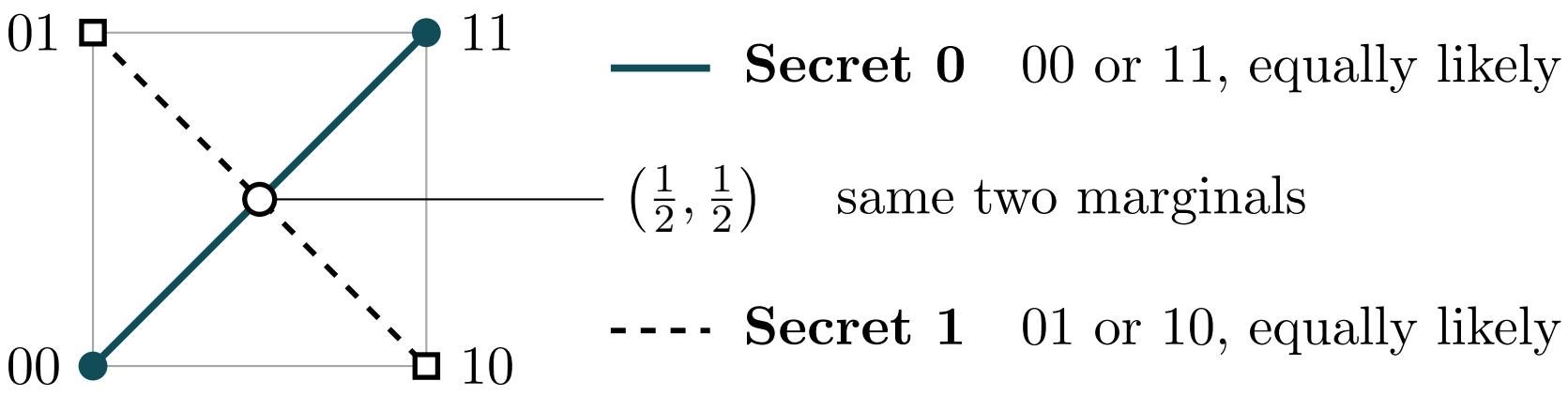

This picture also shows why a list of individual marginals will not do
in general. If Alice and Bob were \emph{jointly} unauthorized, the
construction would fail. The event that their bits agree has probability
one for one secret and zero for the other. We therefore give every
possible joint observation of each maximal unauthorized coalition
its own coordinate.
\startpage
\subsection{One coordinate for each observation}
The two diagonals suggest a general question. How many points in
\(d\) dimensions guarantee \(k\) disjoint groups that can all be
averaged, with suitable weights, to the same point?

\paragraph{Affine Tverberg theorem \cite{tverberg}.}
For integers \(d\geq 1\) and \(k\geq 2\), a list of at least
\((k-1)(d+1)+1\) points of \(\mathbb R^d\) can be partitioned
into \(k\) nonempty parts whose convex hulls have a common point.
The parts partition the indices, so repeated vectors are allowed.
For \(k=2\) this is Radon's theorem. Here one part will correspond
to each possible value of the secret. We can choose different
probabilities within different parts because privacy asks for a
common law of the observations.
\begin{lemma}\label{lem:labels}
Let \(C\) be a nonempty finite set of tuples on \(P\), such that the projection to each
qualified coalition is injective on \(C\). Let \(\mathcal U\) be the maximal unqualified
coalitions, \(\pi_U\) the coordinate projection, and \(d=\sum_{U\in\mathcal U}|\pi_U
C|\). There is a perfect sharing of a uniform \(k\)-valued label whenever \(2\le k\le
1+\lfloor(|C|-1)/(d+1)\rfloor\), using only tuples of \(C\).
\end{lemma}
\begin{proof}
For each row \(x\) form the vector \(v(x)\in\mathbb R^d\) given by
\[
      v(x)_{U,y}=\mathrm{1}\{\pi_U(x)=y\}
      \qquad (U\in\mathcal U,\ y\in\pi_U C).
\]
The bound on \(k\) is equivalent to \(|C|\ge(k-1)(d+1)+1\).
Tverberg's theorem gives classes \(C_1,\ldots,C_k\) and a common
point \(z\). For each secret \(s\), choose weights \(w_s(x)\ge 0\)
on \(C_s\) summing to one with \(\sum_{x\in C_s}w_s(x)v(x)=z\).
Draw a row \(X\) from that distribution. Then
\[
  \Pr[X_U=y\mid S=s]
     =\sum_{x\in C_s} w_s(x)\mathrm{1}\{\pi_U(x)=y\}
     = z_{U,y}.
\]
The right side is independent of \(s\). This proves privacy for every
maximal unauthorized coalition and hence for all their subsets.
Every qualified coalition identifies the row, which belongs to just
one class. It therefore recovers \(s\). For the fixed partition the
matching equations, normalization and nonnegativity define a nonempty
rational polytope, so rational weights suffice.
\end{proof}

\lead{Why four rows were enough in Figure~\ref{fig:square}.}
The lemma counts four indicators, two per observer, so its sufficient
bound for two classes asks for six rows. But each pair of indicators
sums to one. Dropping one per observer leaves exactly the two coordinates
in the picture. In dimension two, Tverberg's bound for two classes is
\(1\cdot(2+1)+1=4\).

\subsection{Finding enough distinguishable rows}
Lemma~\ref{lem:labels} converts a ratio of two counts into a secret
alphabet size. The numerator counts usable rows. The denominator
counts observable outcomes, summed over unauthorized views. A
basis has rank \(R\), whereas every unauthorized view has rank
at most \(R-1\). The difference pays for one unit of secret entropy per unit of share entropy in the limit.

\begin{theorem}\label{thm:primal}
If \(M\) is a finite, loopless, almost-entropic matroid of rank \(R>0\), the access
structure of its spanning sets has perfect-scheme complexity \(1\).
\end{theorem}
\startpage
\begin{proof}
Write \(r\) for its rank and use base-two logarithms. Fix \(0<\epsilon<1/4\).
Almost-entropicity supplies a finite joint law \(Z=(Z_i)\) and a common scale
\(\lambda>0\) such that
\[
  |H(Z_A)-\lambda r(A)|<\epsilon\lambda\qquad(A\subseteq P).
\]
For discrete witnesses of finite entropy one obtains finite alphabets by retaining an
increasing finite set of symbols in each coordinate and merging the rest into one symbol.
The entropy of each joint view increases to its original entropy under these refining
partitions. Since there are finitely many coalitions, one truncation suffices for all
views, with the approximation initially chosen at a smaller tolerance.

\lead{Rows with uniform fibers.}
A joint type specifies the number of occurrences of each possible
joint outcome in a list of \(L\) trials. Its type class contains
all lists with those counts. We use only the counts, so the original
law need not be rational. For fixed \(Z,\lambda\), take joint types of length \(L\)
converging to the law of \(Z\). Let \(T\) be the joint type class and \(T_A\) the
corresponding marginal type class. Permutations of the \(L\) trial positions act
transitively on \(T_A\), so the projection \(T\to T_A\) is onto with all fibers of size
\(|T|/|T_A|\). The multinomial formula and Stirling's estimate give
\(\bits|T_A|=LH(Z_A)+o(L)\), uniformly over the finitely many \(A\).

\lead{Exact recovery.}
Let \(\mathcal B\) be the set of bases. Repeatedly choose one row and delete all
remaining rows matching it on any basis. The selected set \(C\) projects injectively on
each basis, hence on each spanning set. At most \(\sum_{B\in\mathcal B}|T|/|T_B|\) rows
disappear at each choice. Consequently
\[
 |C|\ \ge\ \left(\sum_{B\in\mathcal B}|T_B|^{-1}\right)^{-1}
       \ \ge\ \min_{B\in\mathcal B}|T_B|/|\mathcal B|.
\]
\lead{How large a secret fits?}
Each basis has rank \(R\). For an unauthorized \(U\), we have
\(|\pi_U C|\le |T_U|\) and \(r(U)\le R-1\). Both the number of bases and
the number of maximal unauthorized coalitions are fixed as \(L\) grows. For the dimension
\(d\) in Lemma~\ref{lem:labels}, we obtain
\begin{align*}
 \bits|C|&\ge L\lambda(R-\epsilon)-o(L),\\
 \bits(d+1)&\le L\lambda(R-1+\epsilon)+o(L).
\end{align*}
Choose \(k=\lceil |C|/(d+1)\rceil=1+\lfloor (|C|-1)/(d+1)\rfloor\). For large \(L\) it is
at least two. The secret has entropy \(\bits k\ge L\lambda(1-2\epsilon)-o(L)\). Each
share satisfies \(H(X_i)\le\bits|\pi_i C|\le L\lambda(1+\epsilon)+o(L)\) since every
singleton has rank one. The limiting upper bound on the cost is
\((1+\epsilon)/(1-2\epsilon)\). Letting \(\epsilon\) decrease to zero gives the upper
bound 1.

For the lower bound, take any basis \(B\), participant \(i\in B\), and
\(U=B\setminus\{i\}\). Exact privacy and recovery give \(H(S)=I(S;X_i\mid X_U)\le
H(X_i)\). This holds in every perfect scheme.
\end{proof}

\lead{What if cost is measured by alphabet size?}
As Peng \cite[p.~3]{peng} observed, the same example answers
Bogdanov's Conjecture~1 \cite{bog}. Write the alphabet rate as
\(\log|\mathcal S|/\log M\), where \(\mathcal S\) is the secret alphabet
and \(M\) is the largest share alphabet size. Relabel shares in a common alphabet of size
\(M\). Our bounds on \(\log k\) and \(\log|\pi_i C|\) give rates approaching
one. Choose a finite scheme of rate greater than \(1925/1926\).
For any finite dual scheme choose the secret uniformly. Then
\(H(S)=\log|\mathcal S|\) and \(H(X_i)\le\log M\), so Section~\ref{sec:dual}
bounds its rate by \(1925/1926\). Even changing the secret alphabet
cannot match the first rate. This leaves the binary threshold case in
Bogdanov's Conjecture~3 untouched.

\startpage
\section{A uniform cost bound for the dual}\label{sec:dual}
\subsection{From near-optimal shares to the original rank}
The dual of a polymatroid need not be entropic. We use it only to
obtain inequalities between ranks. The information inequality at
the end of the proof will be applied to an actual conditional entropy
profile. In this section \(R=89\).
Let a perfect scheme for \(\dual\) have largest share-to-secret entropy ratio
\(1+\delta\). Connectivity gives \(\delta\ge0\) by the pivotal argument above. Let \(s\)
denote the secret coordinate, \(E=P\cup\{s\}\), and \(h\) the joint entropy profile
divided by \(H(S)\). For a set function \(f\), write \(f(i\mid A)=f(A\cup\{i\})-f(A)\).
Define the dual polymatroid
\[
       g(T)=h(E\setminus T)+\sum_{j\in T}h(\{j\})-h(E).
\]
It is normalized and submodular. Its one-element increments are nonnegative since
\(h(i\mid A)\le h(\{i\})\), and \(g(\{i\})\le1+\delta\) for participants. Also
\(g(\{s\})=1\), since \(P\) recovers \(s\). The crucial increment reverses the access
rule a second time. We have
\[
       g(s\mid A)=1-h(s\mid P\setminus A)
\]
because the complement in \(E\) loses precisely \(s\) when \(s\) joins
\(A\). If \(A\) spans, its complement in \(P\) is unauthorized in the dual,
so \(h(s\mid P\setminus A)=1\) and \(g(s\mid A)=0\). Otherwise
\(g(s\mid A)=1\).

The following estimate explains why considering another entropy
table cannot avoid the obstruction. On a basis every participant
must contribute at least one unit. Once a basis is present, every
further participant contributes at most the excess \(\delta\).

\begin{lemma}\label{lem:stability}
For every \(A\subseteq P\), with \(n=|P|\),
\[
                       0\le g(A)-r(A)\le n\delta.
\]
\end{lemma}
\begin{proof}
For a nonspanning \(U\) and a spanning \(U\cup\{i\}\), the chain rule gives
\[
  g(i\mid U)-g(i\mid U\cup\{s\})=g(s\mid U)-g(s\mid U\cup\{i\})=1.
\]
The two increments on the left differ by one and both lie in \([0,1+\delta]\).
Thus \(g(i\mid U)\ge1\) and \(g(i\mid U\cup\{s\})\le\delta\).

\lead{First bound the full set.}
Add the elements of a basis \(B\) in any order. The increment for \(i\) is at
least its value at \(B\setminus\{i\}\), hence at least one. So
\(R\le g(B)\le R(1+\delta)\). For \(x\notin B\), looplessness and basis exchange give
\(b\in B\) such that \((B\setminus\{b\})\cup\{x\}\) is a basis. Apply the second bound at
\(U=B\setminus\{b\}\) and enlarge the conditioning set. Then \(g(x\mid B\cup\{s\})\le
g(x\mid U\cup\{s\})\le\delta\). Since \(g(s\mid B)=g(s\mid B\cup\{x\})=0\), it follows
that \(g(x\mid B)\le\delta\). Summing gives \(g(P)\le
R(1+\delta)+(n-R)\delta=R+n\delta\).

\lead{Now bound an arbitrary set.} Choose a basis \(I\) of \(A\) and extend it to a basis
\(I\cup J\) of \(P\). Put \(t=r(A)\), so \(|J|=R-t\). Each increment along \(I\) is at
least one by the basis argument, so \(g(A)\ge t\). For \(j\in J\), the set
\(A\cup(J\setminus\{j\})\) has rank
at most \(t+|J|-1=R-1\), but adding \(j\) completes a spanning set.
Thus \(j\) is pivotal there. By diminishing returns its increment is
at least one even when fewer members of \(J\) are present. Adding the elements of \(J\)
in any order gives \(g(A)+R-t\le g(P)\), proving the upper bound.
\end{proof}

\startpage
\subsection{The five-variable obstruction}
We now compress the 175 coordinates to five block variables.
Conditioning on the secret produces a table that satisfies every
linear homogeneous entropy inequality. Its expression in terms
of the transformed table includes extra additive terms. The
balance of the inequality below cancels precisely those terms.
For \(J\subseteq K\), let \(k(J)=h(G_J\cup\{s\})-h(\{s\})\). This is the normalized
conditional entropy of the corresponding block variables given the secret. For a set
function \(f\), use
\[
 I_f(a;b\mid c)=f(ac)+f(bc)-f(abc)-f(c),
 \qquad I_f(a;b)=f(a)+f(b)-f(ab)-f(\varnothing).
\]
In the next display all terms use \(f\). The
Makarychev--Makarychev--Romashchenko--Vereshchagin inequality \cite{mmrv} is \(\mathcal
L(f)\ge0\) for entropy profiles, with
\begin{align*}
 \mathcal L(f)={}& I(a;b\mid c)+I(b;c\mid a)+I(c;a\mid b)\\
 &+I(b;c\mid d)+I(b;c\mid e)+I(d;e)-I(b;c).
\end{align*}
In particular \(\mathcal L(k)\ge0\). For finite laws this follows by conditioning on each
secret value and averaging. For discrete laws of finite entropy, finite truncations
converge on the finitely many entropy coordinates in this linear inequality. Only the
inequality is passed to the limit. The privacy and recovery identities used above are
those of the original scheme.

Substituting the definition of \(g\) gives
\begin{equation}\label{eq:conditioned}
  k(J)=g(P\setminus G_J)-g(P)+\sum_{i\in G_J}h(\{i\}).
\end{equation}
Write \(\alpha_J\) for the coefficient of \(f(J)\) in \(\mathcal L(f)\). The constant and
single-block additive terms in \eqref{eq:conditioned} vanish because \(\sum_J\alpha_J=0\)
and \(\sum_{J\ni i}\alpha_J=0\) for each block index \(i\). The positive coefficients are
\(2,2,3,1,1,1,1\) at \(ab,ac,bc,bd,cd,be,ce\), respectively. Their sum is 11.

\lead{Where the gap comes from.} Put \(q(J)=p(K\setminus J)=r(P\setminus G_J)\). For
example, complementing the indices in the first term gives
\[
 I_q(a;b\mid c)=p(bde)+p(ade)-p(de)-p(abde)=81+81-72-89=1.
\]
Here are all seven values, with the last subtracted just once.
\begin{center}
\begin{tabular}{@{}c c c c c c c@{}}
\toprule
\(I_q(a;b\mid c)\)&\(I_q(b;c\mid a)\)&\(I_q(c;a\mid b)\)&\(I_q(b;c\mid d)\)&\(I_q(b;c\mid e)\)&\(I_q(d;e)\)&\(I_q(b;c)\)\\
\midrule
1&1&1&2&2&0&8\\
\bottomrule
\end{tabular}
\end{center}
Thus \(\mathcal L(q)=1+1+1+2+2+0-8=-1\). Lemma~\ref{lem:stability} bounds every
\(g(P\setminus G_J)-q(J)\) between zero and \(175\delta\). An error at a negative
coefficient can only lower the sum.
The seven positive coefficients have total weight 11, so even if
each receives the largest allowed error, we obtain
\[
  0\ \le\ \mathcal L(k)
    =\sum_{J\subseteq K}\alpha_J g(P\setminus G_J)
    \ \le\ -1+11\cdot175\,\delta .
\]
To offset a deficit of one we need \(1925\delta\ge1\).
This proves the claimed dual bound.

\startpage
\subsection{Taking the infimum}
To take the infimum over dual schemes we still need one such scheme. For each minimal
qualified set of the dual, give its members an additive sharing of the same fair bit over
\(\mathbb F_2\), with independent randomness across sets conditional on the bit. A
qualified coalition completes at least one sharing. An unqualified coalition sees a
proper subset of each sharing, with joint law independent of the bit. This finite
construction, the dual bound, and Theorem~\ref{thm:primal} applied to \eqref{eq:rank}
prove Theorem~\ref{thm:main}.

\section{What the Lean proof checks}
Lean verifies Theorem~\ref{thm:main} for the 175 named participants.
In \code{RefereeBridge.lean}, \code{actualCosts} collects the largest
share-to-secret ratios of schemes with positive secret entropy and
finite coordinate entropies. It requires a decoder on each qualified
set at every positive-mass outcome and independence for each
unauthorized view. For discrete laws these conditions are equivalent
to the two entropy identities in Section~2. The alphabet-rate observation
in Section~4 is a consequence in the text.

In \code{RefereeDual.lean}, \code{csirmaz\_exact\_infima} proves
the two numerical claims in Theorem~\ref{thm:main}. The separate
declaration \code{csirmaz\_connected\_strict\_separation} includes the
participant count, monotonicity, the empty and full sets, the dual
rule and connectivity of both structures. Neither requires a hypothesis
about the existence of schemes.
\begin{center}\small
\begin{tabular}{@{}p{0.48\linewidth}p{0.45\linewidth}@{}}
\toprule
Claim & Lean declaration\\
\midrule
Entropy approximation for the explicit rank & \code{rank\_entropy}\\
Finite perfect schemes for every slack \(\eta>0\) & \code{primal\_certificate}\\
From decoders and privacy to entropy bounds & \code{perfect\_discrete\_cost}\\
Each feasible dual cost satisfies the lower bound & \code{discrete\_dual\_lower}\\
A finite scheme for the dual & \code{dual\_witness}\\
The infima in Theorem~\ref{thm:main} & \code{csirmaz\_exact\_infima}\\
\bottomrule
\end{tabular}
\end{center}

The namespace \code{CsirmazAudit.Counterexample175} contains the first
four declarations. The other two belong to \code{CsirmazAudit.Referee}.
The formal construction
can use all unauthorized views and allows \(1-3\epsilon\) in place of
the limiting \(1-2\epsilon\) in Section~\ref{sec:perfect}. Both rates
tend to one. The formal dual construction uses one independent mask per
unauthorized coalition. It gives everyone the secret masked by the
sum of all masks and gives each mask to everyone outside its coalition.
A qualified set collects every mask. An unauthorized set lacks at least
its own mask.

The proof package includes 64 Lean modules, checksums, a replay script
and the ATLAS license for the convex geometry sources. All 64 modules
were compiled and kernel-checked with Lean 4.33.1 and pinned Mathlib. The closing
declarations use \code{propext}, \code{Classical.choice} and \code{Quot.sound}.

\lead{Limits of the result.}
We have separated two infima. We have neither determined the exact
dual value nor shown that an ideal scheme attains the primal value.
The latter would be needed to use this example to settle
Csirmaz's Conjecture~2 on duals of ideal structures.

\startpage
\section*{Declarations}
\paragraph{Funding.} This research received no specific grant.
\paragraph{Competing interests.} The author is employed by OpenAI and
conducted this research independently in a personal capacity.
The author declares no other relevant interests.
\paragraph{Data and code availability.} The rank data appear in this
article. The
\href{https://github.com/sarveshkapre/discoveries/tree/cd1dabbb5110d5c01432aff04f0899aa4c658e0e/solves/csirmaz-duality/formal}{versioned
Lean sources and replay instructions}
are publicly available with the first version \cite{first}.
\paragraph{Author contributions and AI disclosure.}
Sarvesh Kapre directed the investigation and requested that the argument be tested
against Csirmaz's original definitions. ChatGPT and OpenAI Codex contributed to the
construction, the mathematical argument, the Lean formalization, computational checks and
manuscript drafting. A separate AI-assisted check compared the operational theorem with
the conjecture. OpenAI Codex also assisted with the revision of the exposition.

\end{document}